# Random Forest Based Classification of Phase, Neutral, and Ground Faults in Multi-Grounded Four-Wire Distribution Feeders

**Muhamad Umar Afzaal[1], Mattewos Tefferi[2], Tapio Mantysalo[2], Chanaka Keerthisinghe[2], David Raschka[2], Aubin Reynolds[3], Yilu Liu[1,4]**

1. The University of Tennessee, Knoxville, USA
2. G&W Electric Co, Illinois, USA
3. Randolph Electric Membership Corp, North Carolina, USA
4. Oak Ridge National Laboratory, Tennessee, USA

## SUMMARY

This paper presents a return-path-sensitive artificial intelligence framework for fault classification in multi-grounded, three-phase four-wire medium-voltage distribution feeders. The study addresses a key limitation in conventional protection analytics, where line-to-ground (L-G) and line-to-neutral (L-N) faults are commonly grouped as generic ground faults despite producing distinct neutral-current and return-path characteristics in four-wire systems. A detailed PSCAD/EMT model of a North Carolina distribution feeder is developed with explicit representation of the neutral conductor, multi-grounded pole resistances, unbalanced phase loading, and center-tapped transformers. A comprehensive EMT-based simulation is performed by systematically varying feeder operating conditions, phase-load imbalance, and fault resistance to generate a dataset covering all considered fault types. Measurement devices are attached at multiple locations along the feeder, corresponding to the actual field sensor locations. The measured current data are further processed into engineered features to enhance the discriminative capability and classification accuracy of the Random Forest model. The classifier is trained to identify all fault types, including L-G and L-N faults. The resulting confusion matrix shows an overall accuracy of 98.9%, with all single-line L-G and L-N faults classified correctly. The results demonstrate that L-N faults are observable and separable in explicitly modeled four-wire feeders and should be treated as distinct events in protection and operational analytics. An online fault-diagnosis tool is developed using the trained AI model to classify feeder faults in real time from measured current signatures. By distinguishing L-G and L-N events, which are typically treated as the same ground-fault condition in conventional protection and control operations, the proposed tool provides operators with return-path-sensitive fault identification. This capability enables accurate event interpretation, efficient crew dispatch, targeted inspection of neutral and grounding infrastructure, faster outage restoration, and early recognition of hazardous fault conditions, thereby supporting wildfire-risk mitigation and enhanced public safety.

## KEYWORDS

mafzaal2@utk.edu

# INTRODUCTION

Medium-voltage distribution feeders in North America are commonly constructed and operated as three-phase, four-wire systems, in which a neutral conductor is installed along the feeder and grounded at multiple locations [1]. In such systems, the multi-grounded neutral should not be treated as an ideal zero-potential reference. Rather, it is a physical conductor with finite longitudinal impedance, discrete grounding connections, and continuous neutral-current components produced by phase-load unbalance, single-phase laterals, and service-transformer connections [2]. Consequently, the measured fault signature is governed not only by the faulted phase and fault resistance, but also by the neutral-conductor impedance, grounding-electrode resistance, soil or earth-return path, load asymmetry, feeder topology, and sensor location [3]. Fault classification is a core function for distribution-system protection, outage management, post-event engineering analysis, and crew dispatch. Conventional relay logic can reliably detect severe overcurrent events; however, modern distribution feeders increasingly include single-phase laterals, voltage regulators, large data-center loads associated with AI computing, distributed energy resources (DERs), and inverter-based resources (IBRs) [4-5]. These elements can alter loading patterns, voltage profiles, fault-current contributions, current directionality, and transient waveform characteristics. As a result, multi-point measurements and data-driven classification methods have become increasingly attractive for improving distribution-system fault interpretation, particularly in feeders where conventional substation-only measurements may not provide sufficient information to distinguish similar fault signatures [6-8]. Artificial-intelligence and machine-learning-based fault classification and location methods have been widely investigated for distribution systems. Early approaches focused on extracting discriminative information from voltage and current waveforms using signal-processing techniques. For example, quarter-cycle voltage and current signatures have been processed using wavelet-based feature extraction and supplied to multi-stage classifiers for faulted-phase and grounding-status identification [9]. Adaptive neuro-fuzzy inference systems have also been applied to distribution fault classification by combining neural-network learning with fuzzy-rule-based decision logic [10]. Wavelet entropy and neural-network methods have been used for fault-section identification and fault-location estimation in distribution networks [11], while wavelet-based extreme learning machines have been proposed for distribution-grid fault-location applications [12]. ANN-based approaches have also been investigated for fault classification and location identification in smart distribution networks, including applications using advanced metering infrastructure and real-time data [13], [14].

More recent studies have integrated machine-learning classifiers with voltage and current features to improve fault discrimination across different feeder configurations. Discrete wavelets transform coefficients and statistical features extracted from three-phase current signals have been used with ANN, multilayer perceptron, and extreme learning machine classifiers for fault detection, classification, and location in radial distribution grids [15]. Support vector machines with radial-basis-function kernels have been trained using simulated fault cases on benchmark distribution systems under different fault types and fault-impedance values [16]. Deep-learning methods have also been applied to active distribution networks, where convolutional neural networks are used to learn fault-sensitive patterns directly from voltage and current signals in feeders with distributed generation [17]. Multi-task latent-structure learning has been introduced to improve fault classification when labeled fault records are limited [18], and micro-PMU-based machine-learning methods have been investigated for smart distribution-network fault-location applications [19]. Other recent approaches include fault classification and localization schemes for distribution networks [20], super-resolution and graph neural network methods for fault classification and location using measurements from selected buses [21], and Grassmann-manifold-based representations for capturing nonlinear fault-feature relationships in reduced-dimensional spaces [22]. Although these studies demonstrate significant progress in data-driven distribution fault classification, most existing methods follow the conventional short-circuit taxonomy, in which faults are classified as single-line-to-ground, line-to-line, double-line-to-ground, three-phase, or equivalent phase-combination classes such as AG, BG, CG, AB, ABG, and ABC. In this taxonomy, the “ground” label primarily indicates the involvement of an earth or grounded return condition, while the neutral conductor is generally not modeled as a separate physical return path or treated as an independent classification target. Even in studies that use neutral current as a feature for distinguishing grounded and ungrounded events, the classifier typically does not separate line-to-ground contacts from line-to-neutral contacts as distinct operational events. Therefore, a phase conductor contacting the neutral conductor is commonly absorbed into the broader ground-fault category from the perspective of protection analytics and fault labeling.

This limitation is significant for multi-grounded, three-phase, four-wire distribution feeders. In these systems, line-to-ground and line-to-neutral faults can produce different spatial distributions of phase current, neutral current, and return-path current, even when the faulted phase and fault resistance are similar. Treating these events as a single ground-fault class can obscure diagnostically important information related to neutral integrity, grounding-infrastructure condition, return-path behavior, and field hazard assessment. Therefore, a return-path-sensitive classification framework is needed to distinguish not only the faulted phase set, but also the physical return mechanism involved in the fault.

Another limitation of many reported methods is that they are commonly validated using simplified radial feeders, laboratory testbeds, or standard IEEE benchmark feeders such as the IEEE 34-bus, IEEE 37-bus, and IEEE 123-bus systems [15], [16], [18], [19], [21], [22]. Although these systems are valuable for algorithm development and repeatable benchmarking, they may not fully capture the topology, neutral-grounding practices, service-transformer connections, unbalanced loading, pole-grounding resistances, and sensor-placement constraints of an actual utility feeder.

This paper addresses these gaps by developing a return-path-sensitive artificial-intelligence framework using a detailed PSCAD/EMT model of a real North Carolina distribution feeder. The model explicitly represents phase conductors, neutral conductors, multi-grounded pole resistances, unbalanced phase loading, single-phase laterals, center-tapped distribution transformers, and measurement locations corresponding to the actual field sensing architecture. Unlike conventional fault-classification approaches that group line-to-ground and line-to-neutral events into a single ground-related class, the proposed framework explicitly distinguishes these events as separate return-path-dependent fault classes. By jointly identifying the faulted phase set and the physical return mechanism, the proposed method provides higher-resolution fault interpretation for protection analytics, online fault-diagnosis tools, operator decision support, crew dispatch, outage restoration, neutral and grounding infrastructure assessment, and hazardous-event mitigation.

## EMT MODEL DEVELOPMENT OF DISTRIBUTION FEEDER

The case-study system used in this work is an actual medium-voltage distribution feeder, Circuit 7B, operated by Randolph Electric Membership Corporation (Randolph EMC) in a rural service territory near Raleigh, North Carolina. The feeder has an approximate length of 6.39 miles and supplies approximately 1.5 MW of total load distributed nonuniformly along the main feeder and laterals. Like many rural North American distribution feeders, Circuit 7B is radially operated, geographically extended, and electrically unbalanced because the connected loads are not equally distributed among phases A, B, and C. These characteristics make the feeder a representative system for investigating unbalanced fault behavior, particularly ground-return and neutral-return fault mechanisms in a three-phase, four-wire, multi-grounded distribution network. The original feeder data were obtained from the WindMil distribution planning model and converted into a PSCAD/EMT model for transient and fault-current studies. In the PSCAD model, each feeder section is represented using its corresponding phase configuration and line parameters. Loads are placed at their respective feeder locations with the appropriate unbalanced phase allocation. Unlike simplified distribution models in which the neutral is merged with the ground reference, the neutral conductor was explicitly modeled as a separate electrical path. This modeling choice is essential for evaluating the propagation of neutral current and for distinguishing line-to-ground (L-G) faults from line-to-neutral (L-N) faults.

### A. EMT Modeling Challenges

During the EMT model development, several practical limitations were identified. First, the standard PSCAD library does not provide a built-in center-tapped distribution transformer model suitable for representing typical North American secondary service connections. Second, many available PSCAD benchmark distribution feeders, including common IEEE test-feeder implementations, either represent the neutral through an ideal ground reference or omit the explicit neutral conductor. Such representations are not sufficient for studying neutral-current propagation, pole-ground current division, or L-N fault signatures. Third, the original utility planning data did not include pole-level neutral grounding resistance values. These grounding resistances strongly influence neutral voltage, neutral current division, and the measured fault-current profile along the feeder.

To address these limitations, a custom center-tapped transformer model was developed using a single-phase, three-winding transformer configuration. In addition, the feeder neutral was explicitly modeled as a metallic conductor rather than being merged with the ground node. The neutral conductor was then multi-grounded through discrete pole-grounding resistors placed along the feeder. The selected grounding-resistance range was guided by practical grounding standards and utility design practice: the NESC grounding requirement commonly uses 25 Ω as an upper resistance criterion for grounding electrodes, IEEE Std. 142 reports that lower resistance values are typically obtained using multiple interconnected electrodes and that values on the order of 10–25 Ω are representative for many distribution grounding applications, while large substations may achieve approximately 1–5 Ω. Therefore, grounding resistances in the range of 1–20 Ω were used in the EMT study to cover both low-resistance and practical pole-grounding conditions. This modeling structure preserves the electrical separation between the neutral conductor and earth, allowing the EMT simulations to capture the different return-current distributions produced by L-G and L-N faults.

## B. L-G/L-N Fault Difference

The physical distinction between L-G and L-N faults can be interpreted through their different current-injection and return-path mechanisms. Although both fault types may involve the same faulted phase and similar fault resistance, their initial return paths are different. In an L-G fault, the fault current is first injected into the earth or grounding network. The current then returns to the source through a combination of soil paths, pole-grounding electrodes, and the multi-grounded neutral conductor, as shown in Fig. 1. In contrast, in an L-N fault, the fault current is injected directly into the metallic neutral conductor at the fault point before dividing among the neutral conductor, pole-grounding electrodes, and earth-return paths, as shown in Fig. 2. Therefore, the distinction between L-G and L-N faults is not determined solely by the total fault-current magnitude, but also by how the return current is spatially distributed along the neutral and grounding network. The physical distinction between L-G and L-N faults can be summarized using approximate return-path impedance expressions. These expressions are not used directly by the classifier; rather, they provide a compact interpretation of why the same faulted phase can produce different measured current signatures when the neutral conductor and grounding network are modeled explicitly.

$$I_{f,G}(m) \approx \frac{V_\phi(m)}{Z_\phi(s,m) + R_f + Z_E(m)} \tag{1}$$

$$I_{f,N}(m) \approx \frac{V_\phi(m)}{Z_\phi(s,m) + R_f + [Z_N(m) \parallel Z_{GN}(m)]} \tag{2}$$

Here, $m$ is the fault location, $s$ is the source side, $Z_E$ is the distributed earth/pole-ground return impedance, $Z_N$ is the metallic-neutral return impedance, and $Z_{GN}$ is the effective shunt path from the neutral into the multi-grounded network. In an L-G event, current enters the earth network first ; in an L-N event, current is injected directly into the metallic neutral. The measured difference is therefore not only the magnitude of $I_f$ but also the spatial profile of $I_N(\mathrm{i})$ along the feeder.

$$I_N(i) - I_N(i+1) + \frac{V_N(i)}{R_g(i)} + I_{\mathrm{load},N}(i) + I_{\mathrm{fault},N}(i) = 0 \tag{3}$$

Equation (3) expresses neutral-node current balance in simplified steady-state notation. It shows why neutral current depends on the local neutral voltage, pole grounding resistance, load-unbalance current, and any fault current injected into the neutral or ground network. A classifier that observes $I_N$ at several locations can therefore infer information about the return path that a single phase-current measurement cannot provide.

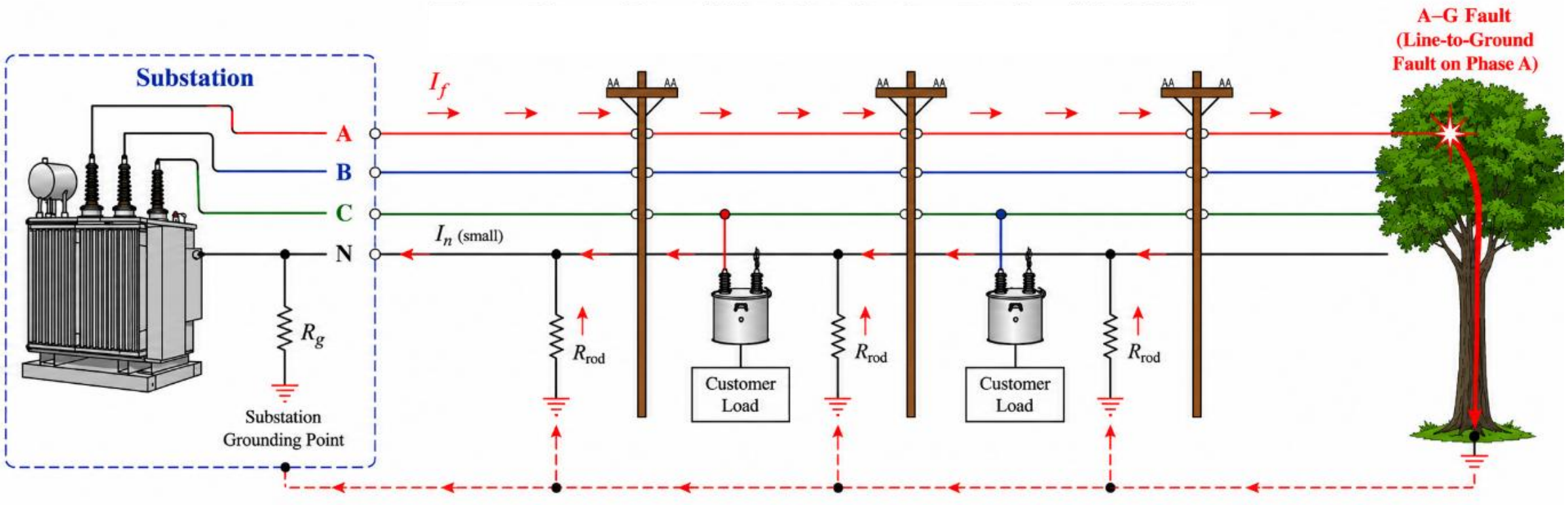

*Fig. 1: L-G Fault current path*

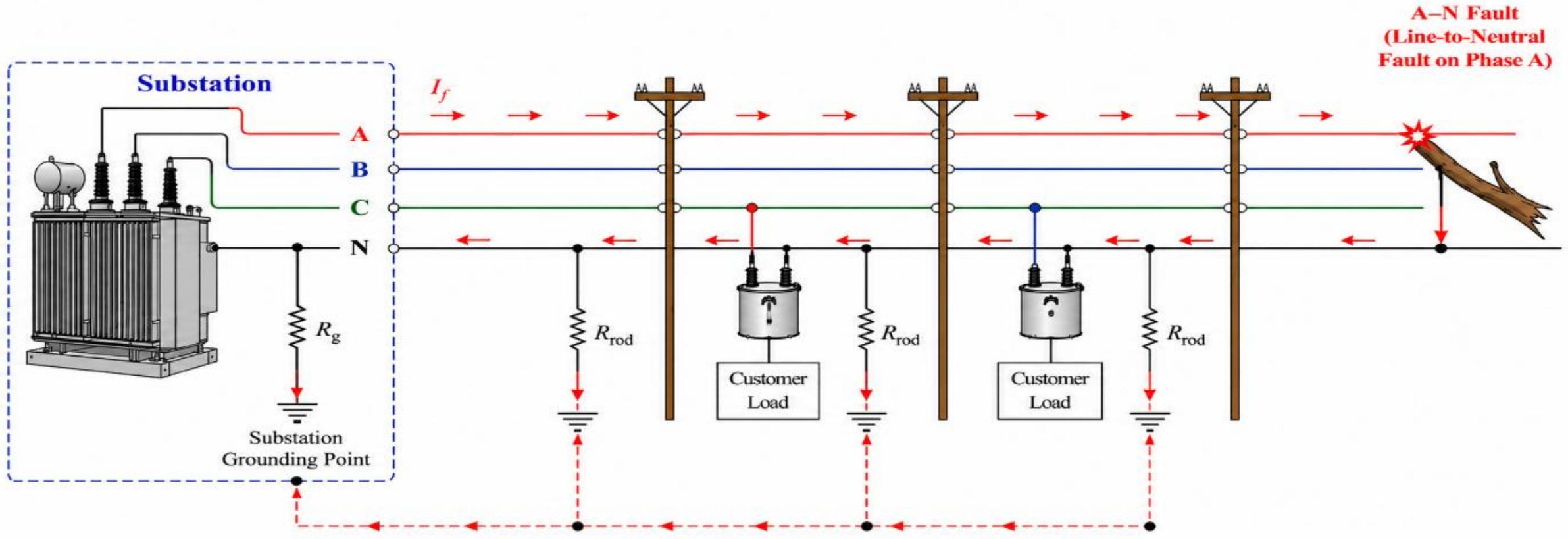

*Fig. 2: L-N Fault current path*

Fig. 3 compares the measured current distribution along circuit 7B for two fault conditions: a single-phase LG fault and a single-phase LN fault. In both cases, the fault is applied at the remote end of the feeder, the fault resistance is fixed at 15 Ω, and all other operating conditions are kept unchanged. The horizontal axis represents the measurement location along the feeder, where location 1 is closest to the substation and location 7 is farthest from the substation and closest to the faulted end. Fig 3a shows the current profile during the L-G fault. The current is highest near the substation, approximately 647.7 A at measurement location 1, and decreases monotonically as the measurement location moves away from the substation. At the remote end of the feeder, the current decreases to approximately 57 A. This strong decreasing trend indicates that, for the L-G fault, a significant portion of the fault current returns through the grounding system and distributed earth-return paths rather than remaining confined to the neutral conductor. Therefore, the neutral current observed along the feeder is strongly affected by the grounding network, pole-grounding resistance, and measurement location. In contrast, Fig. 3(b) shows the current profile for the L-N fault. The neutral current at the substation-side measurement location is approximately 643.1 A, which is very close to the corresponding L-G fault value of 647.7 A. However, unlike the L-G case, the L-N fault current does not decrease monotonically along the feeder. Instead, the current decreases from measurement location 1 toward measurement locations 4 and 5, where the minimum values are approximately 521 A, and then increases again toward the remote end, reaching approximately 619 A at measurement location 7. This behavior indicates that the L-N fault produces a different return-current distribution in the neutral conductor. Because the fault is directly connected to the metallic neutral path, a large portion of the return current remains in the neutral conductor, especially near the faulted section. As a result, the downstream neutral-current magnitude remains high and increases near the fault location. The most important observation from Fig. 3 is that the substation-side current magnitudes for the two fault types are nearly identical. The difference between the L-G and L-N currents at measurement location 1 is only about 4.6 A, which is less than 1% of the measured current magnitude. Therefore, if the protection system or operator relies only on the substation neutral-current measurement, the two fault types may appear almost indistinguishable. This represents a key limitation of conventional single-ended protection and monitoring schemes, because both fault types can produce similar source-side residual or neutral-current magnitudes under the same fault resistance and loading conditions. However, the current profiles along the feeder are clearly different. For the L-G fault, the current decreases continuously from the substation toward the remote end. For the L-N fault, the current follows a non-monotonic profile, with relatively high neutral-current magnitudes near both the substation and the faulted section. From a protection and fault-classification perspective, this result shows that the spatial gradient of neutral current can be used as a discriminating feature between L-G and L-N faults.

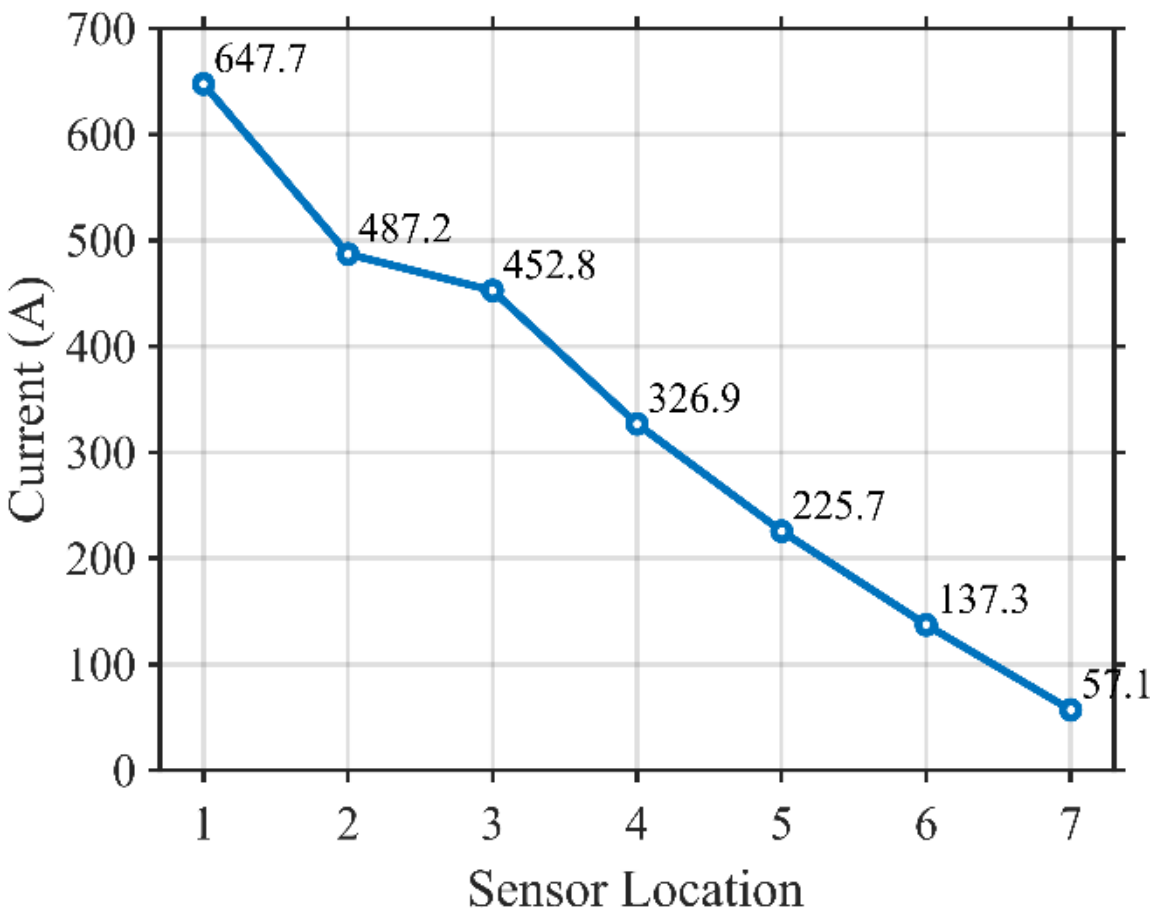

*Fig. 3a: L-G Fault Signature*

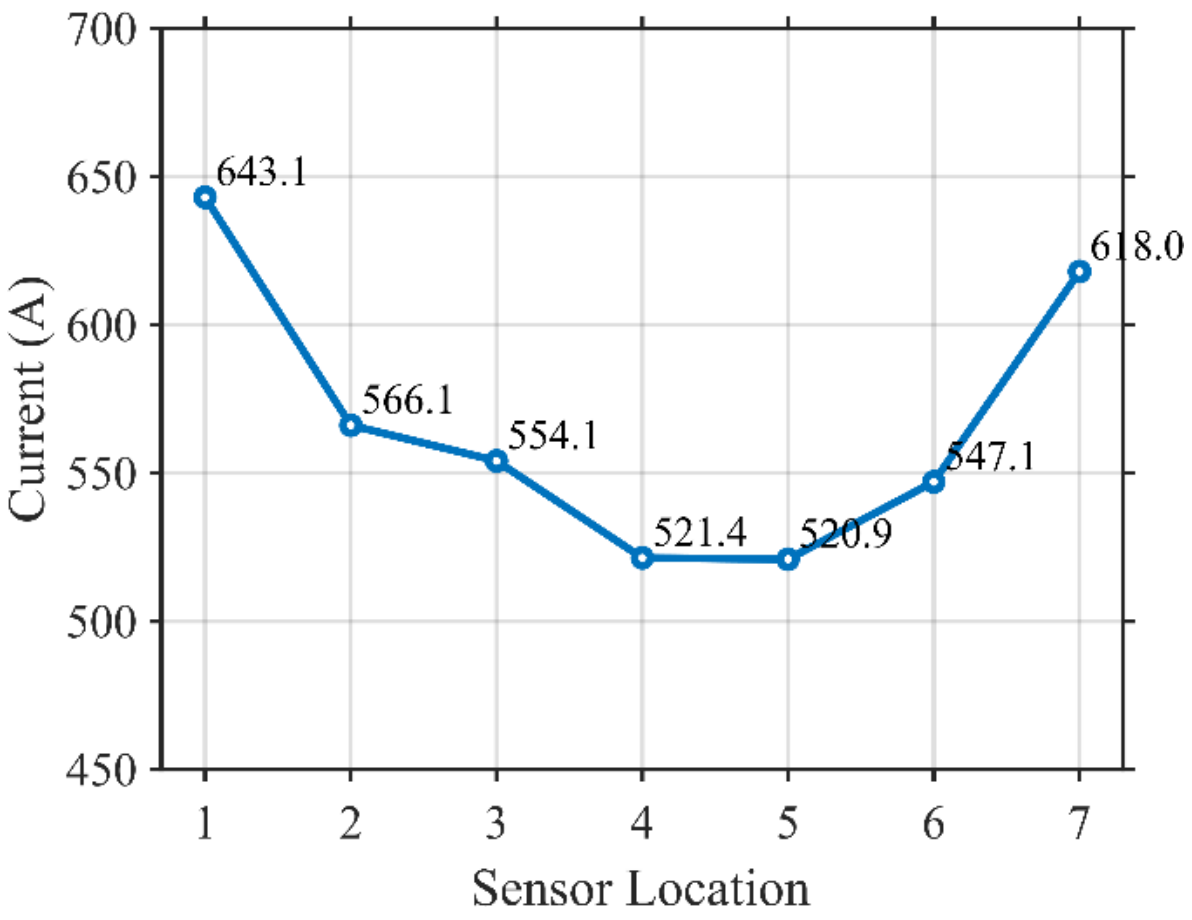

*Fig. 3b: L-N Fault Signature*

## AI-BASED FAULT CLASSIFICATION FRAMEWORK

The proposed Random-Forest-based fault-classification framework is developed to identify both the faulted phase combination and the physical return path of a fault in a four-wire, multi-grounded distribution feeder. The classification target consists of fourteen fault classes, as summarized in Fig. 4. Single-phase, double-phase, and three-phase phase combinations are considered. For each phase combination, two return-path labels are defined: ground-return faults, denoted by G, and neutral-return faults, denoted by N. The resulting class set is A-G, A-N, B-G, B-N, C-G, C-N, AB-G, AB-N, BC-G, BC-N, CA-G, CA-N, ABC-G, and ABC-N. In this formulation, the phase label identifies the energized conductor or conductor pair involved in the fault, whereas the return-path label identifies whether the current initially returns through the ground/earth network or through the metallic neutral conductor.

### A. Dataset Generation for Classification

To develop the database for classification, extensive EMT simulations were performed under systematically varied operating conditions. The complete dataset contains fourteen fault classes, with 200 independent simulated scenarios generated for each class. Therefore, a total of 2,800 fault scenarios were produced for model training and evaluation. The EMT simulations were repeated by varying the system loading condition and the fault resistance so that the dataset represents a broad range of practical operating states and fault-current levels. In this study, the fault locations were kept fixed for each fault type to isolate the effect of operating-condition variations and fault resistance on the measured electrical signatures. This approach ensures that the trained classifier learns the distinguishing characteristics of each fault type from the current patterns rather than relying only on changes caused by fault-location variation. The EMT outputs were then processed to construct the feature matrix. The dataset was divided into training and testing subsets using a 70% - 30% split. Accordingly, 1,960 cases were used for model training, and the remaining 840 cases were reserved for independent testing. Since each of the fourteen classes contains the same number of simulated scenarios, the dataset is balanced. This balance reduces bias toward any particular fault label and enables a fair assessment of the proposed classification method across all return-path-dependent fault classes.

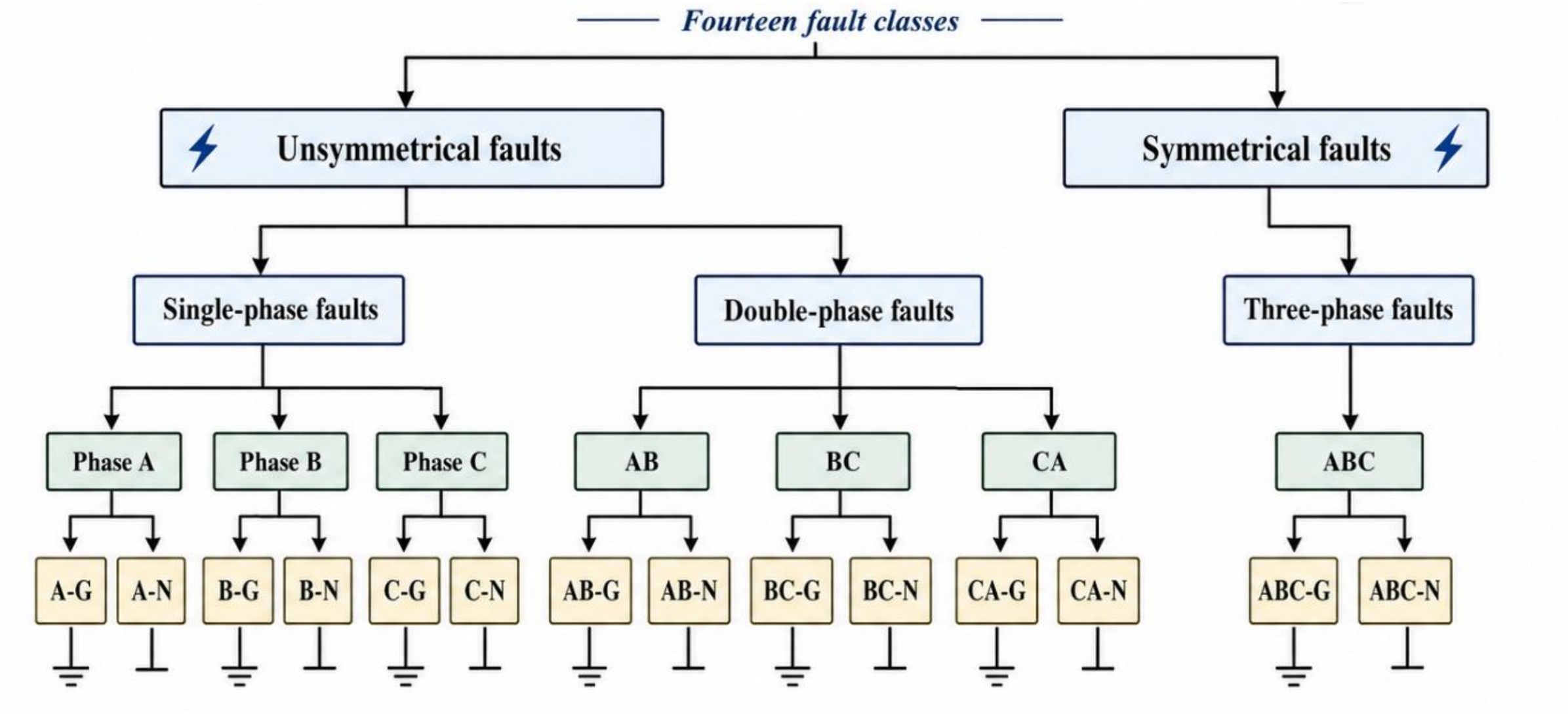

*Fig. 4. Fault taxonomy used for the Random-Forest classification framework.*

The input variables are the phase and neutral current measurements obtained from seven locations along the feeder. These measurements include IA1-IA7, IB1-IB7, IC1-IC7, and IN1-IN7, where the subscript denotes the measurement location. The distributed nature of these measurements is essential because the proposed classification problem depends not only on the local magnitude of the fault current, but also on how current is redistributed along the feeder neutral and grounding network. In addition to the raw current measurements, engineered features are formed to improve the separability of the fault classes. These features include mean values, current drops between upstream and downstream measurement points, phase-to-neutral and location-to-location current ratios.

## B. Random Forest Classifier

A Random Forest (RF) classifier is adopted because the proposed fault-identification problem is a structured tabular classification task with physically meaningful features, moderate dimensionality, and a finite set of class labels. Unlike a single decision tree, which may generate highly specific decision boundaries and overfit the training data, an RF model constructs an ensemble of de-correlated decision trees and combines their outputs to reduce variance. This structure allows the model to capture nonlinear interactions among electrical features.

Fig. 5 illustrates the RF workflow used in this study. The EMT-derived measurements and labels are first organized into a feature matrix. During ensemble construction, each tree is trained using a bootstrap sample of the training data, and each split is selected from a randomly selected subset of input features. This bagging and random-subspace mechanism prevents the ensemble from relying excessively on a single dominant channel and encourages the model to use complementary information from phase-current, neutral-current, and spatial feeder measurements. During inference, a new fault record is passed through all trained trees, and the individual tree predictions are aggregated by majority voting. The resulting vote proportions provide an engineer-facing confidence indicator and can also be used to flag uncertain cases for operator review. For a node t containing training samples from C fault classes, the class probability $p_c(t)$ is estimated as the fraction of samples in node t that belong to class c. The node impurity is measured using the Gini index,

$$G(t) = 1 - \sum_{c=1}^{C} p_c(t)^2 \tag{4}$$

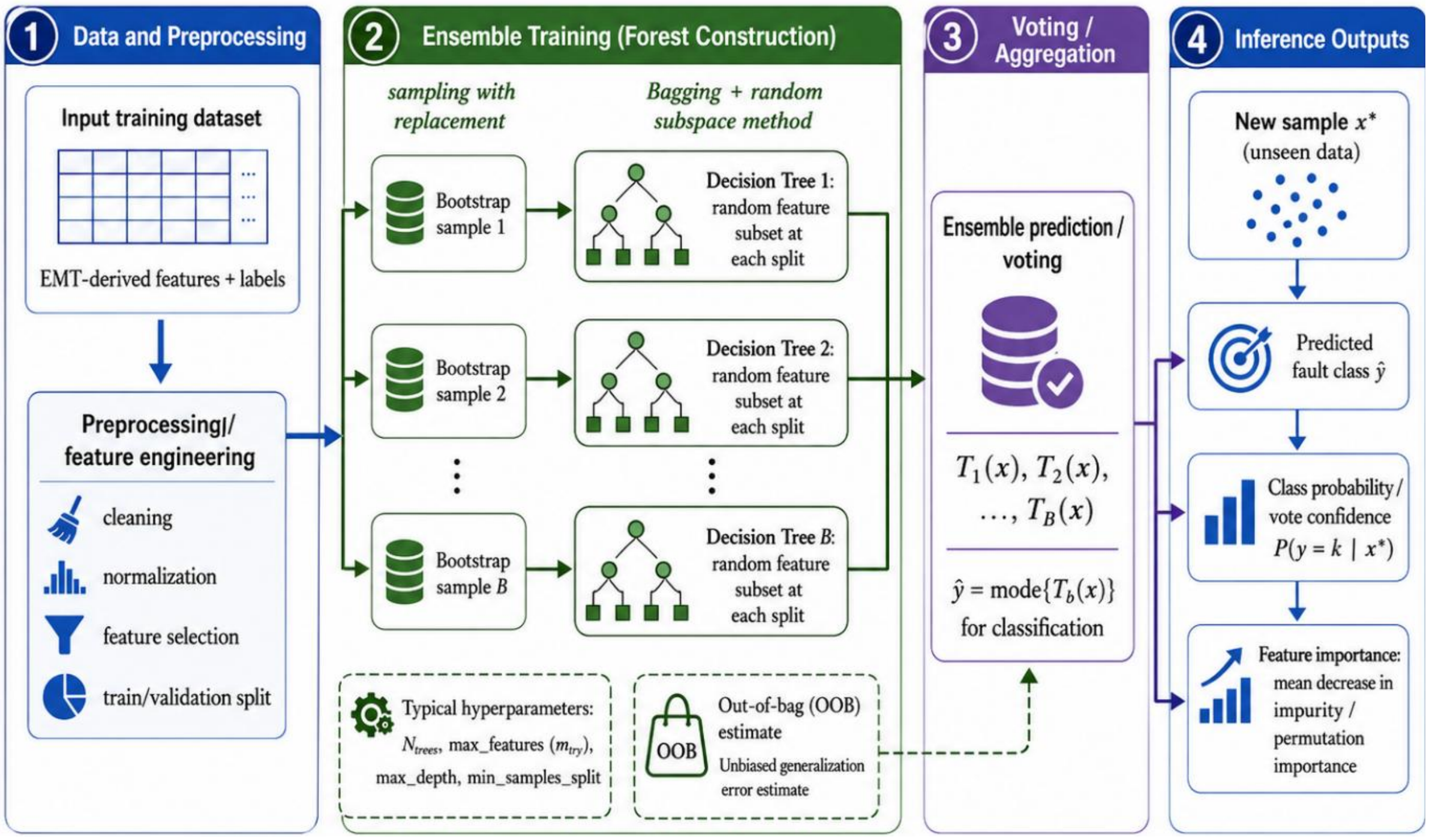

*Fig. 5. Random Forest classification architecture.*

Where $G(t)$ is the impurity of node t. A pure node, containing samples from only one class, has zero Gini impurity, whereas a node containing a mixture of several fault classes has a higher impurity and is therefore a candidate for further splitting. For a candidate split that divides node t into left and right child nodes $t_L$ and $t_R$ with $n_L$ and $n_R$ samples, respectively, the reduction in impurity is computed as

$$\Delta G = G(t) - \left[\frac{n_L}{n_t} G(t_L) + \frac{n_R}{n_t} G(t_R)\right] \tag{5}$$

where $n_t$ is the number of samples reaching node t and $n_t = n_L + n_R$. The selected split is the one that maximizes the impurity decrease among the candidate thresholds and randomly selected features. This criterion is appropriate for the present multi-class problem because all fourteen fault types are represented in the probability vector at each node; therefore, no binary reformulation of the classification target is required. The same splitting procedure is applied recursively until a stopping condition is reached, such as the maximum tree depth, the minimum number of samples per leaf, or the absence of a split that provides meaningful impurity reduction. For inference, the feature vector x associated with a new fault event is passed through all B trained trees. Each tree $T_b$ assigns the event to one of the possible fault classes according to the terminal leaf reached by x. The final RF output is obtained by majority voting,

$$\hat{y}(x) = \text{mode}\{T_b(x): b = 1,2, \ldots, B\} \tag{12}$$

where $T_b(x)$ is the class predicted by the $b^{th}$ tree. In addition to the predicted class, the proportion of trees voting for each class can be used as a confidence-like diagnostic,

$$P(y = c \mid x) = \frac{1}{B} \sum_{b=1}^{B} \mathbf{1}\,[T_b(x) = c] \tag{13}$$

where 1[.] is the indicator function. A high maximum vote proportion indicates that most trees agree on the same fault class, whereas a low or dispersed vote distribution indicates ambiguity. In a protection application, such ambiguous cases can be flagged for operator review, additional sensor validation, or auxiliary protection logic. Equation (13) corresponds to the common hard-voting interpretation in which each tree contributes one class vote. If probabilistic leaf outputs are used, the same concept can be implemented by averaging the class-posterior vectors generated by all trees.

# CLASSIFICATION RESULTS

The proposed RF based classifier was evaluated on the independent test set containing 840 fault cases, with 60 test samples assigned to each of the fourteen classes. Using the compact ten-tree ensemble, the classifier correctly identified 831 of the 840 test cases, corresponding to an overall accuracy of 98.9%. This result indicates that the engineered phase-current, neutral-current, current-ratio, and spatial-gradient features provide strong separability among the return-path-sensitive fault classes.

## A. Confusion Matrix

The confusion matrix in Fig. 6 shows that ten of the fourteen classes are classified without error. The off-diagonal entries are concentrated in physically adjacent classes. Eight of the nine errors preserve the faulted phase combination and interchange only the return-path label. Specifically, 1 of the 60 AB-N cases is classified as AB-G, 4 of the 60 ABC-N cases are classified as ABC-G, and 3 of the 60 BC-N cases are classified as BC-G. The remaining error corresponds to 1 of the 60 BC-G cases being classified as B-G, which preserves the ground-return label but misses the second phase of the two-phase BC fault. No A-G, A-N, B-N, C-G, C-N, CA-G, or CA-N test case is misclassified, and there is no confusion between different single-line faulted phases.

*Confusion matrix of the fourteen-class Random Forest*

| Actual \ Pred. | A-G | A-N | AB-G | AB-N | ABC-G | ABC-N | B-G | B-N | BC-G | BC-N | C-G | C-N | CA-G | CA-N |
|---|---|---|---|---|---|---|---|---|---|---|---|---|---|---|
| **A-G** | **60** | 0 | 0 | 0 | 0 | 0 | 0 | 0 | 0 | 0 | 0 | 0 | 0 | 0 |
| **A-N** | 0 | **60** | 0 | 0 | 0 | 0 | 0 | 0 | 0 | 0 | 0 | 0 | 0 | 0 |
| **AB-G** | 0 | 0 | **60** | 0 | 0 | 0 | 0 | 0 | 0 | 0 | 0 | 0 | 0 | 0 |
| **AB-N** | 0 | 0 | **1** | **59** | 0 | 0 | 0 | 0 | 0 | 0 | 0 | 0 | 0 | 0 |
| **ABC-G** | 0 | 0 | 0 | 0 | **60** | 0 | 0 | 0 | 0 | 0 | 0 | 0 | 0 | 0 |
| **ABC-N** | 0 | 0 | 0 | 0 | **4** | **56** | 0 | 0 | 0 | 0 | 0 | 0 | 0 | 0 |
| **B-G** | 0 | 0 | 0 | 0 | 0 | 0 | **60** | 0 | 0 | 0 | 0 | 0 | 0 | 0 |
| **B-N** | 0 | 0 | 0 | 0 | 0 | 0 | 0 | **60** | 0 | 0 | 0 | 0 | 0 | 0 |
| **BC-G** | 0 | 0 | 0 | 0 | 0 | 0 | **1** | 0 | **59** | 0 | 0 | 0 | 0 | 0 |
| **BC-N** | 0 | 0 | 0 | 0 | 0 | 0 | 0 | 0 | **3** | **57** | 0 | 0 | 0 | 0 |
| **C-G** | 0 | 0 | 0 | 0 | 0 | 0 | 0 | 0 | 0 | 0 | **60** | 0 | 0 | 0 |
| **C-N** | 0 | 0 | 0 | 0 | 0 | 0 | 0 | 0 | 0 | 0 | 0 | **60** | 0 | 0 |
| **CA-G** | 0 | 0 | 0 | 0 | 0 | 0 | 0 | 0 | 0 | 0 | 0 | 0 | **60** | 0 |
| **CA-N** | 0 | 0 | 0 | 0 | 0 | 0 | 0 | 0 | 0 | 0 | 0 | 0 | 0 | **60** |

## B. Classification Report

The class-wise classification report in Table I summarizes the precision, recall, and F1-score obtained for each of the fourteen fault classes. All single-phase classes achieve unity precision, recall, and F1-score, indicating that the proposed classifier accurately identifies both the faulted phase and the return-path label for line-to-ground and line-to-neutral events. The CA-G and CA-N multi-phase classes also achieve unity performance across all three metrics. The lowest recall is observed for the ABC-N class, where 4 of the 60 test samples are classified as ABC-G, resulting in a recall of 0.93. Correspondingly, the lowest precision is observed for ABC-G, because this class receives four additional predictions from ABC-N, resulting in a precision of 0.94. The BC-G and BC-N classes exhibit a similar but less pronounced return-path ambiguity. Despite these localized misclassifications, all classes maintain an F1-score of at least 0.97, and the macro-averaged F1-score is 0.989. These results indicate that the classifier preserves strong class-wise performance and that the remaining errors are primarily associated with distinguishing the ground-return and neutral-return labels of high-current multi-phase faults, rather than with identifying the faulted phase combination.

*Table I : Per-class precision, recall and F1-score*

| Fault type | Precision | Recall | F1-score | Support |
|---|---|---|---|---|
| **A-G** | 1.00 | 1.00 | 1.00 | 60 |
| **A-N** | 1.00 | 1.00 | 1.00 | 60 |
| **AB-G** | 0.98 | 1.00 | 0.99 | 60 |
| **AB-N** | 1.00 | 0.98 | 0.99 | 60 |
| **ABC-G** | 0.94 | 1.00 | 0.97 | 60 |
| **ABC-N** | 1.00 | 0.93 | 0.97 | 60 |
| **B-G** | 0.98 | 1.00 | 0.99 | 60 |
| **B-N** | 1.00 | 1.00 | 1.00 | 60 |
| **BC-G** | 0.95 | 0.98 | 0.97 | 60 |
| **BC-N** | 1.00 | 0.95 | 0.97 | 60 |
| **C-G** | 1.00 | 1.00 | 1.00 | 60 |
| **C-N** | 1.00 | 1.00 | 1.00 | 60 |
| **CA-G** | 1.00 | 1.00 | 1.00 | 60 |
| **CA-N** | 1.00 | 1.00 | 1.00 | 60 |

## ONLINE TOOL DEVELOPMENT AND FIELD DEPLOYMENT

The trained fault-classification model is also evaluated using available distribution-feeder fault records provided by Randolph EMC. The tool correctly classified the evaluated field events, indicating that the learned fault model is applicable to practical feeder measurements. This result is important because the proposed framework is intended not only as an offline classification algorithm, but also as an operational decision-support tool for utility fault analysis. By identifying both the faulted phase combination and the physical return path, the tool provides more informative fault interpretation than conventional labels. In particular, distinguishing line-to-ground and line-to-neutral events can assist engineers in determining whether a disturbance is primarily associated with earth-return behavior, neutral-conductor involvement, grounding-infrastructure conditions, or potential field-safety concerns. To translate the trained model into a practical engineering application, the RF classifier is integrated into a web-based tool. The objective of this tool is to provide utility engineers and field crews with immediate fault interpretation from measured feeder-current data. The deployed implementation uses the same feature-extraction pipeline developed during training. The application accepts PMU data streams or recorded measurement containing phase and neutral currents from the available feeder sensors. From these inputs, the tool automatically computes the engineered features required by the RF model and predicts one of the fourteen return-path-sensitive fault classes. In addition to the final class label, the tool reports the class-probability distribution obtained from the RF vote proportions. This probability distribution provides a confidence-like diagnostic that allows operators to distinguish high-confidence predictions from cases that may require additional review.

The next stage of deployment is to integrate the tool directly with online field measurements from feeder sensors or PMUs. In this configuration, synchronized current measurements from the feeder would be streamed to the feature-extraction module, processed by the trained RF model, and displayed in near real time through the web interface or a utility control-room dashboard. Such integration would allow control engineers to receive immediate predictions of the faulted phase combination and return-path type after a disturbance is detected. This capability can support faster crew dispatch, improved restoration planning, and more informed assessment of neutral- and grounding-related field conditions.

## CONCLUSION AND FUTURE WORK

This paper presented a return-path-sensitive AI-based fault-classification framework for multi-grounded, three-phase, four-wire distribution feeders. A detailed PSCAD/EMT model of a real North Carolina feeder is developed with explicit representation of the phase conductors, neutral conductor, pole-grounding resistances, unbalanced loading, single-phase laterals, and center-tapped distribution transformers. This modeling structure enabled the physical distinction between line-to-ground and line-to-neutral faults to be captured through their different neutral-current and return-path signatures. EMT-generated dataset containing 2,800 fault scenarios is developed for fourteen fault classes by varying loading conditions and fault resistance values. The RF classifier achieved 98.9% overall accuracy. The confusion-matrix and class-wise classification report showed that all single-phase faults are classified correctly and that the remaining errors are limited to return-path ambiguity in a small number of multi-phase faults. These results indicate that the proposed features capture physically meaningful differences between ground-return and neutral-return events, rather than relying only on fault-current magnitude. The trained model is also integrated into an online web-based tool and evaluated using available Randolph EMC field fault records, where it correctly classified the evaluated events.

Future work will focus on integrating the developed tool with online feeder measurements from field sensors and PMUs so that synchronized phase and neutral current data can be streamed directly into the feature-extraction and classification pipeline. This integration will enable near-real-time prediction of the faulted phase combination, return-path type, and model confidence for utility control-room applications.